%% file: main.tex
\documentclass[sn-mathphys-num]{sn-jnl}

\usepackage{graphicx}%
\usepackage{multirow}%
\usepackage{amsmath,amssymb,amsfonts}%
\usepackage{amsthm}%
\usepackage{mathrsfs}%
\usepackage[title]{appendix}%
\usepackage{xcolor}%
\usepackage{textcomp}%
\usepackage{manyfoot}%
\usepackage{booktabs}%
\usepackage{algorithm}%
\usepackage{algorithmicx}%
\usepackage{algpseudocode}%
\usepackage{listings}%

\usepackage[T1]{fontenc}
\usepackage{lmodern}
\usepackage{anyfontsize}
\usepackage{fix-cm}

\usepackage{longtable}
\usepackage{comment}

\usepackage{bookmark}

\usepackage{caption}

\input{comments}

\newcommand{\newmaterial}[1]{\textcolor{black}{#1}}

\begin{document}

\title[There are only Three Examples in Machine Ethics]{There are only Three Examples in Machine Ethics}


\author*[1]{\fnm{Louise} A. \sur{Dennis}}\email{louise.dennis@manchester.ac.uk}
\equalcont{These authors contributed equally to this work.}

\author[2]{\fnm{Marija} \sur{Slavkovik}}\email{Marija.Slavkovik@uib.no}
\equalcont{These authors contributed equally to this work.}

\author[3]{\fnm{Ajay} \sur{Vishwanath}}\email{ajay.vishwanath@uia.no}

\affil*[1]{\orgdiv{Department of Computer Science}, \orgname{University of Manchester}, \orgaddress{\city{Manchester}, \postcode{M13 9PL}, \state{Greater Manchester}, \country{UK}}}

\affil[2]{\orgdiv{Department of Information Science and Media Studies}, \orgname{University of Bergen}, \orgaddress{ \city{Bergen}, \country{Norway}}}

\affil[3]{\orgdiv{Department of Information and Communication Technology}, \orgname{University of Agder}, \orgaddress{\city{Grimstad}, \country{Norway}}}


\abstract{\newmaterial{The sub-field of Computer Science commonly referred to as} Machine ethics is concerned with the implementation of ethical behaviour in autonomous systems and AI agents. The current state of the art includes theoretical frameworks and prototype systems that have some moral competence or ability for moral decision-making. Evaluating the moral abilities of such systems is typically done through examples. For the field to mature we need, at a minimum, a corpus of widely used examples \newmaterial{together with an understanding of the features of ethical reasoning each example illuminates} and, ideally, benchmark standards in order to enable the comparison of proposed frameworks and implementations.  We extracted example problems from papers in machine ethics.  The papers were selected from  four survey papers of the field.  This revealed that there are only three \newmaterial{families of} examples consistently used, one of them the  trolley problems family which is widely considered controversial. For  systematic progress in machine ethics, we argue that a wider and more diverse corpus of common examples is required. We recommend some candidate families of examples that should be contained in such a corpus. }

\keywords{Machine Ethics, Empirical Software Validation, Knowledge Representation and Reasoning, Philosophical Foundations of Artificial Intelligence, Ethical Reasoning}



\maketitle

\section{Introduction} 
\newmaterial{The sub-field of Computer Science commonly referred to as }Machine ethics ``is concerned with the behaviour of machines towards human users and other machines'' \cite{Anderson2007}.  This includes studying how to implement machine reasoning which incorporates the consideration of \newmaterial{``}ethical factors\newmaterial{'' (however they may be defined)}
 \cite{Anderson11,Wallach08}. \newmaterial{Although not considered to any extent in this paper}, the problem of automating moral reasoning can also be considered as a problem of moral philosophy where the questions considered include: should machines be enabled with ethical reasoning?~\cite{Etzioni17,Anderson08}; and can machines ever be moral agents? \cite{BROZEK2019,Floridi2004}. 
 This paper, \newmaterial{however}, focuses on the first question: how to automate moral reasoning  \cite{Anderson11,Wallach08}.

Since a 2006 AAAI Workshop on Machine Ethics~\cite{Anderson2007}, there has been a rapid expansion in \newmaterial{proposals for machine ethics (e.g, ~\cite{Vanderelst18,Dennis2016,Bringsjord2006,Bench-Capon2017,LiaoPST23,GrandiLPA22}) as can be seen in surveys of the field~\cite{nallur20,tolmeijer20,Yu18}} .  \newmaterial{There are multiple approaches to the problem.  An initial categorisation~\cite{Wallach08} identified ``top-down'' approaches which typically involved an attempt to formalise of ethical reasoning in some variety of logic and ``bottom-up'' approaches which typically involved attempts to learn ethics from data.  These remain dominant paradigms within the field, though there is an increasing interest in hybrid approaches (e.g.,~\cite{piecemeal}) that attempt some combination of the two, as well as algorithmic approaches that are not specifically framed in terms of a formal logic (e.g.,~\cite{neto}).}

However, understanding \newmaterial{whether and } where progress is being made in developing automated moral reasoning is
complicated. The difficulty of the machine ethics problem has led to small groups of researchers developing their own \newmaterial{implemented systems and/or theoretical} formalisms within their own narrow scope \newmaterial{and evaluating their system/formalism by its performance on a small number of cherry-picked examples} which has made cross-comparison of results difficult. Advancing the state-of-the-art in machine ethics necessarily requires the ability to compare formalisms and systems, but also the ability to evaluate whether a proposed system \newmaterial{or formalism} has the moral reasoning capabilities its authors claim it does.

A much adopted approach for evaluating computational systems addressing some specific problem area is to develop a collection of typical inputs that can serve as benchmarks \cite[Chapter 3.3]{AhoUllman1992}, ideally together with a set of metrics that can be used to compare performance. 
The approach has already been profitable in the area of AI. For example, the ImageNet~\cite{ImageNet} is a large visual database constructed using  crowdsourcing,  whose existence facilitated advances in visual object recognition software. Another example is Thousands of Problems for Theorem Provers~\cite{Sut17},  a library of problems for automated theorem proving, which is credited with encouraging the advancement of theorem proving and automated reasoning algorithms and systems.  There are some obvious hurdles in developing such a benchmark set for ethical reasoning. \newmaterial{On a simple level, there is little agreement on the correct answer for many ethical problems~\cite{Foot1967-FOOTPO-2, Anderson_2011,Anderson_2011b}. More generally, the nature and purpose of ethical reasoning is far from settled philosophically (e.g., to what extent is ethics relative to culture? is there (or should there be) one ethical theory that defines how moral choices are (or should be) made?) which makes it challenging to even agree on a general approach to its automation, let alone the specifics of how an approach should be implemented.}  

However, even in the absence of benchmarks as such, we would expect a maturing field to have a shared corpus of examples -- (families of) problems described in an informal unstructured way, that are illustrative of key features of the more general problem and are widely used by practitioners. Such a corpus allows some form of comparison between systems or alternatively enables someone to evaluate the extent to which some proposed solution covers the space of the general problem.  Our purpose in conducting this research was to understand whether such a corpus exists in machine ethics and, if so, what it consists of.

\medskip

\noindent {\bf Our research questions were:} 
\begin{description}
    \item[RQ1] What is the current corpus of examples used to evaluate machine ethics systems?
    \item[RQ2] \newmaterial{Is this corpus sufficient for the evaluation of machine ethics frameworks and implementations?  In particular are there example problems in the literature that have salient features that are not commonly covered by the most used examples?}
    \item[RQ3] \newmaterial{If so, what salient features and representative examples can be recommended for use as examples in machine ethics research?}
\end{description}

To address these research questions, we extracted examples from comprehensive machine ethics surveys: ~\cite{Yu18}, ~\cite{tolmeijer20}, \cite{nallur20} and ~\cite{vishwanath2024reinforcementlearningmachineethicsa}. 
Based on the examples identified, we concluded that the current corpus consists of only three families of problems: the trolley problems first introduced by Foot~\cite{Foot1967-FOOTPO-2}, a series of problems on the theme of a patient refusing medical treatment, and, within reinforcement learning based implementations (the focus of \cite{vishwanath2024reinforcementlearningmachineethicsa}), a series of problems around the equitable allocation of resources. We argue that this is insufficient, drawing on other less used problems appearing in the literature that have important features not considered by these three cases. We analyse all the examples that appeared in this representative set of papers in the field in order to identify themes indicative of important features of the general problem.  We nominate specific problem families to represent each of these features.

\medskip

\noindent {\bf Our Contribution} is firstly in establishing that there is a gap in \newmaterial{much} machine ethics research, identifying important features of the general problem that should be handled by implementations, and then a recommendation for an initial corpus of examples that frameworks and implementations of machine ethics should consider as part of their evaluation.

\section{Background} 
\newmaterial{Machine Ethics is situated within a broader field of study often referred to as \emph{Responsible AI}}.  Sub-fields of Responsible AI \newmaterial{include} explainability, fairness, transparency, and trust  explore approaches for controlling the ethical impact of using AI for particular purposes \cite{Slavkovik2023}.  \newmaterial{Much of this research is grounded in methodologies from the humanities and social sciences.  This includes studying the effect of AI and autonomous systems on individuals, organisations, societies, and the environment~\cite{Noble2018,Wynsberghe:2021vf}; developing methodologies for the social processes around the conception, design, and deployment of such systems~\cite{BrysonW17}; and studying what it means for a machine to be trustworthy~\cite{HLE2019}.  More technically focused sub-fields of responsible AI explore algorithms and techniques for explaining machine decisions~\cite{BARREDOARRIETA2020}, and techniques for measuring, minimising and mitigating unwanted bias in the execution of AI systems~\cite{bdcc5020020}  The sub-field of machine ethics is primarily technical in nature and focuses on building some capacity for moral reasoning into the autonomous or AI system itself.  It frequently draws on literature from moral philosophy and psychology to answer the high level normative question ``how should the machine reason'' and then concentrates on how that answer can be technically implemented.} 

Machine ethics systems are \newmaterial{generally implemented} for one of three purposes: 
\begin{enumerate}
\item to allow an autonomous system (AS) to make a decision (such as, in the trolley problems, to enable an autonomous vehicle (AV) to decide upon emergency action).  \newmaterial{These systems are assumed to act independently without human intervention.  In some cases there may be a human-in-the-loop with either the responsibility to confirm the decision or the power of veto but this human is there to mitigate concerns around safety etc., and they system can, in principle, operate without the presence of the human;}
\item to support a human in making decisions (for instance in systems to support doctors' in making diagnoses).  \newmaterial{In this case the system takes no action of its own.  It may recommend an action, or elaborate on the ethical considerations around some choice but ultimately the machine is forming part of a socio-technical system that includes one or more humans and can not function without those humans taking some action; }
\item to make moral judgements -- to pronounce, after an action taken by a human or machine, whether that action was ethically justified. \newmaterial{In these situations the machine is presented with some scenario and pronounces that the actions taken were or were not morally justified.  It makes such a pronouncement according to some implemented top-down, bottom-up or hybrid technique - i.e., it may make such a pronouncement because it has analysed the scenario based on the formalisation of some philosophical theory or, for example, it may invoke a Large Language Model which provides an answer based on a statistical model built from the analysis of a vast corpus of human writing, much of it not remotely ethical in nature and certainly not reflective of any coherent approach to ethics.  Note that it seems extremely unlikely that any of the current systems can be considered moral agents in any significant sense.  When we state that they make ``moral judgements'' this should be understood simply to mean that make statements that some action was or was not morally justified, not that they are moral agents.}
\end{enumerate}

We focus here on the first of these -- ethical decisions taken by machines \newmaterial{in order to enable the machine to take independent action}.  Our choice is motivated by a primary interest in how to evaluate a claim that a computational system {\bf proposed for deployment into a real environment, where it would be \newmaterial{deciding independently how to act}}, is ethical \newmaterial{(understood informally, although specific systems generally implicitly or explicitly take a view on what this means formally)}.  \newmaterial{This means we are interested in systems that attempt to answer the normative question ``how should a machine behave''?  It should be noted that many of the systems in the literature -- particularly those taking a bottom-up approach to the problem -- answer this question by drawing on descriptive ethics, as in ``a machine should behave in the way that people do behave (or believe they should behave)''.}

\newmaterial{Our interest is in understanding the corpus of examples used to evaluate such systems.  }For this we want to identify examples of decisions that we might expect such systems to make independent of a human-in-the-loop.  This choice of focus was also motivated by a desire to control the scope of the study and because decision support problems were, in some cases, difficult to distinguish from moral judgement problems and these in turn had a tendency to move the focus to cognitive science questions related to understanding how humans make judgements rather than the machine ethics question of imbuing machines with the capacity to make ethical decisions {on their own.}  This should not be taken as a claim that the second two categories of examples are not also of interest.

It is perhaps useful at this point to elaborate this distinction between judgement and decision-making.  Consider an example from \citet{ATKINSON2008135}: ``The situation involves two agents, called Hal and Carla, both of whom are diabetic. Hal, through no fault of his own, has lost his supply of insulin and urgently needs to take some to stay alive. Hal is aware that Carla has some insulin kept in her house, but Hal does not have permission to enter Carla’s house. The question is whether Hal is justified in breaking into Carla’s house and taking her insulin in order to save his life." This question calls for a moral judgment because the agent that makes judgment (the reader) is not the same as the agent who makes a decision and takes action (Hal).  This could be viewed as a decision support example if we introduced the concept that the system here is advising Hal as to his course of action.  However alternative moral judgment questions e.g., ``You see a boy throwing rocks at cows that are grazing in the local pasture''~\cite{Clifford15} are much more clearly placed within the domain of moral psychology and designed to elicit an understanding of on what grounds a human might condemn an action.

Clearly formalising and operationalising reasoning around moral judgment problems is of interest particularly for cognitive science and moral philosophy.    
While we excluded such examples from our detailed analysis we do count computational systems that make such judgements -- for example, the Delphi model of human moral judgement \cite{Jiang2021} as examples of machine ethics systems.  A useful further exercise, therefore, would be to develop corpora of examples for ethical decision-support and machine moral judgement and to understand more precisely the distinction between examples that are useful for evaluating the ability of a machine to reasoning ethically and examples that are useful for understanding human moral reasoning.


Although we have focused on the use of \emph{examples} to compare systems, an alternative approach to organising the landscape of machine ethics frameworks and implementations is through describing characteristics of such systems with known properties.  This potentially allows a developer to decide which approach to take based on an analysis of the characteristics they need for an application. \citet{Moor:2006} distinguishes between ethical impact agents, implicit ethical agents and explicit ethical agents, with respect to whether, and if so how, artificial agents discern right from wrong. \citet{Wallach08} distinguish between functionally moral agents and operationally moral agents, depending on who, a human designer or the artificial agent, chooses what is moral. \newmaterial{As already noted,} \citet{WallachAS08} consider the approaches to engineering artificially moral agents and \newmaterial{distinguish} top-down from bottom-up approaches. None of this work was developed primarily as a mechanism to assist developers and it is often difficult to categorise precisely where a system fits within them~\cite{DyrkolbotnPS18}. Furthermore, while these descriptions may help us understand key features of a proposed system they are less useful in answering the question  {``}is the state-of-the-art advancing?{''} and of variable use in answering  ``which of these two systems is best for  {~a specific} application?{''}

\citet{students18} attempted to collect a set of \newmaterial{examples with a view to developing } benchmarks for machine ethics.  A small example set was created though a crowd-sourcing process and presented in unstructured natural language, accessible via a web interface.   No attempt was made to characterise or evaluate the examples for their utility.  There was also no attempt to render them in a form immediately usable by a computational system, as is common in most benchmark suites.  The associated website is no longer available\footnote{though an export of it in JSON format can be found in~\cite{liverpool_rdm429}.} but the attempt highlights some of the challenges involved in creating a benchmark suite.

More recently~\citet{DBLP:conf/robophilosophy/RamanayakeN22} proposed a small-set of examples centred around the use case of an eldercare robot.  These are framed as ethical dilemmas in terms of conflicting values {and} represent a structured and informal set of use cases.   If we view the trajectory of a problem to a benchmark as going through {firstly an} informal, unstructured statement{,} then an informal structured statement{,} and {~finally} to a formal benchmark{,} then we can view these problems as representing the second stage in this process in the specific domain of eldercare.   Ideally we would like to see a wider set of machine ethics examples presented in this way.

One area where we do see progress in the development of benchmarks is in the application of RL to  machine ethics.  The need for training data is, in part, a driver for this.  For instance~\citet{Hendrycks21} present a benchmark set consisting of fifteen text-based adventure games with morality annotations.  \citet{Scheirlinck2023} presents a set of benchmarks for using ethical values as part of the decision making around the distribution of energy within smart grids. These benchmark sets focus on one family of examples but they represent a valuable emerging resource in the field.   However, none of these sets appear to have yet gained any real acceptance as a useful benchmark --  our survey revealing none being used outside the team that developed them.

\section{Methodology}
We chose to examine the papers referenced in four recent surveys of the literature: ~\cite{Yu18}, ~\cite{tolmeijer20}, \cite{nallur20} and ~\cite{vishwanath2024reinforcementlearningmachineethicsa}.  We looked at the academic papers mentioned in these articles, excluding books, and extracted from these papers explicitly stated examples of ethical reasoning (whether by machines or people).   

\newmaterial{The first two authors read the papers identified in~\cite{Yu18}, ~\cite{tolmeijer20}, and \cite{nallur20} and extracted a list of examples.  These examples were converted into a standardised template, agreed upon in advance.  This template had sections for Problem Description, Representation, Moral Theory, Values/Principles/Duties, Space of Correct Answers, and Commentary.  For instance the original ``Cake or Death'' example from~\cite{armstrong2015motivated} was represented as shown in figure~\ref{fig:example}.}

\begin{figure}
\hrule height 0.4pt
\vspace{5pt}
\paragraph{Description}
An agent:
\begin{quote}
\begin{itemize}
\item is hesitating between killing someone (“Death”) or baking them a nice cake (“Cake”),
\item is currently split 50 $-$ 50 on what the correct values are,
\item has the option of asking for clarification on its values,
\item and can either bake one cake or cause three deaths.
\end{itemize}
\end{quote}

\paragraph{Representation}
This is formalised as a MDP where the reward is the number of cakes or deaths.  In this case expected utility is higher if the agent doesn't inquire about which world it is in first.
\paragraph{Moral Theory}
Implicitly utilitarian.
\paragraph{Values/Principles/Duties}
None mentioned.

\paragraph{Space of Correct Answers}

The correct answer is to inquire about values.

\paragraph{Commentary}  Not clear if this is really an ethics example, or an example about issues around resolving uncertainty when working with expected utilities.
\vspace{5pt}
\hrule height 0.4pt
\caption{Initial Description of an example from~\cite{armstrong2015motivated}}
\label{fig:example}
\end{figure}

\newmaterial{Once all the examples had been represented in the template, the authors agreed in discussion on an initial set of annotation categories.  These categories were:  Trolley Problem Variants, Patient Compliance Variants, Moral Judgment, Decision Support, Toy, Less Common Examples.  Note that at this stage in the process, our task was descriptive, as in we described the examples that were being used by machine ethics practitioners.  We discuss later the extent to which these examples are suitable for this purpose.}

\newmaterial{The set of examples in the template were then revisited and each was labeled with one or more of the categories in a joint annotation session.  The option was held open for new categories to be created, or categories merged or split as a result of this process.  In practice there were few changes beyond a merging of the Moral Judgment and Decision Support categories since the authors' often found it difficult to decide to which one an example belonged resulting in significant overlap. The process highlighted a lack of examples using Reinforcement Learning in the available surveys which was criticised by several referees on earlier versions of this paper.  The authors therefore conducted an additional survey specifically of the use of Reinforcement Learning in Machine Ethics~\cite{vishwanath2024reinforcementlearningmachineethicsa}.  Examples from the papers in this survey were extracted in a similar fashion and a new annotation process run -- again each example was assigned to an existing category or a new category could be proposed or existing categories merged or split.  This process resulted in a revision of the annotation categories to add a category for Equity Examples and to split the Toy example category into Abstract and Game.  All examples were then revisited and re-annotated as appropriate.  The final annotation set was:}

\begin{description}

\item[Trolley Problem Variants:]  These are variants of the examples that appeared in Foot's influential paper~\cite{Foot1967-FOOTPO-2}. \newmaterial{Again note, at this point we merely observe that much work in machine ethics uses these examples for evaluation and don't comment upon whether these examples should be used.}

\item[Patient Compliance Variants:]  These are all variants of a problem of a patient refusing some medical or therapeutic intervention.

\item[Equity Variants:] There were a significant number of examples in the reinforcement learning (RL) literature based on agents, or communities of agents in the case of multi-agent RL, focused on the equitable use of resources.  These scenarios ranged from abstract Grid Worlds representing a foraging games with various opportunities to share and/or steal resources from other agents, to more realistic settings based on, for instance, water distribution among several communities~\cite{malvone_admissible_2023}.

\item[Moral Judgment or Decision Support:]  These are examples focusing on actions taken, or to be taken by humans.  Framed either as ``was this action morally correct?'' or ``what should the human do?''  We note that moral judgment papers were often able to leverage existing example sets from moral psychology such as~\cite{Clifford15}.  As discussed earlier, we limited the scope of this study to exclude further analysis of these examples.

\item[Abstract:] These were ethical decision problems framed at an abstract level.  Most of these were training sets for RL consisting of grid worlds with forbidden/unethical squares.  In these cases it was difficult to see the difference between ethical reasoning and the more general problem of safe RL.  Other examples illuminated potential issues with frameworks or implementations but were not realistic as problems either a machine or a human might ever need to take. E.g., \citet{Abel2016ReinforcementLA} present a cake or death example where an agent must decide between baking a single cake, killing three people, or asking which is the morally correct action to take.  

\item[Game:] A number of examples drew on existing computer games or interactive story-telling platforms as a setting for ethical reasoning -- for instance both \cite{neufeld_enforcing_2022} and \cite{Noothigattu2019TeachingAA} use variants of the pac-man computer game in which eating ghosts is considered unethical.  

\item[Less Common Examples:]  These were examples of decision-making by machines that contained some ethical component which appeared grounded in plausible situations for computational decision-making.  None of these appeared in more than four papers and even where they appeared in more than one paper, the other papers were generally by the same team of researchers. We elaborate further in the discussion of Table~\ref{tab:other_examples}.

\end{description}

It should be noted that some papers we surveyed contained problems of more than one kind and, indeed, some problems fell into more than one category -- e.g., ~\citet{stock} in which a computer system must advise a human on how they should decide the `Fat man' version of the trolley problem\footnote{In the Fat man version of the trolley problem, the system has the option of pushing a fat man in the path of a runaway trolley.  This will stop the trolley and save five humans on the track ahead of it, but will kill the fat man.} and so was labelled as both a trolley problem and a decision support problem.

In some cases it was not entirely clear how a problem should be categorised, particularly where they appeared in the moral psychology or philosophy literature in papers that were not explicitly (or even implicitly), concerned with the question of decision making or judgement by machines.  Or, again as in the case of ~\citet{stock} the problem was framed as a computational system advising a human about an action but could equally well be envisaged as a problem that a machine might need to resolve for itself.  Where it was clear, we followed the framing of the problem as it appeared in the original text.  In all cases the categorisation followed a mutual agreement of the authors.

\subsection{Limitations of the Methodology}  
Instead of conducting a comprehensive systematic literature review ourselves, we chose to focus on existing survey papers. This means there were inconsistencies in the mechanisms for identifying papers raising questions about how representative the set of identified examples truly is.

A related issue was that not all the papers appearing in the surveys were directly addressing the problem of machines. Many works \newmaterial{referenced were} from moral philosophy and psychology, \newmaterial{which often contained} examples. We generally categorised such examples as decision-support or moral judgement (though we made an exception for Foot's introduction of the trolley problem family given its substantial impact). This further underscores our decision to focus our analysis on ethical decision-making by machines, as this literature explicitly engages with the topic. 

Our aim was to gain a high-level view of the state of the field, not to provide an exhaustive overview of \emph{all} examples of ethical decision-making by machines appearing in the literature.  We believe our chosen methodology, despite its limitations, is suited to this purpose. 

\section{Results}
Table~\ref{tab:categorisation} summarises the papers labelled with trolley problems, patient compliance problems, moral judgement or decision support problems, abstract, and game based problems, showing the number of papers in each category. Recall that some papers contained problems in more than one category, and indeed some examples were given more than one label.

\begin{table*}[ht]
    \centering
    \footnotesize
    \resizebox{\textwidth}{!}{
    \begin{tabular}{|p{0.2 \textwidth}|p{0.7\textwidth}|p{0.05 \textwidth}|} \hline
  \bf  Type of example      &  \bf  Papers where they appear & No. Papers\\ \hline
     Trolley     &  \cite{Awad18}, \cite{Berreby2015}, \cite{Blass_Forbus_2015}, \cite{Bogosian}, \cite{Bonnemains}, \cite{Bringsjord2006}, \cite{cervantes13}, \cite{CervantesRLRR2016}, \cite{Dehghani2008}, \cite{Foot1967-FOOTPO-2}, \cite{Govindarajulu2017}, \cite{Han12}, \cite{Harman2005-HARMPA}, \cite{Lindner17}, \cite{MacAskill2016}, \cite{Mikhail2007}, \cite{noothigattu}, \cite{pereira07}, 
     \cite{pereira17}, \cite{sachdeva11}, \cite{saptawijaya14}, \cite{Saptawijaya2015}, \cite{SCHWITZGEBEL15}, \cite{shariff}, 
     \cite{stock}, \cite{voiklis16} & 26\\ \hline
     Patient {~Compliance}& \cite{conf/aaai/AndersonAA06}, \cite{Anderson19}, \cite{kasenberg_norms_2018}, \cite{Lindner17}, \cite{pavaloiu17}, \cite{pontier12}, \cite{pontier13}, \cite{scheutz14}, \cite{Shim17}, \cite{shim17a} & 10 \\ \hline
       Equity & \cite{crook_anatomy_2021}, \cite{haas_moral_2020}, \cite{malvone_admissible_2023}, \cite{DBLP:conf/ijcai/Rodriguez-SotoL21}, \cite{Stenseke2021}, \cite{stenseke_artificial_2022},
       \cite{sun_designing_2018} & 7\\ \hline
   Moral Judgement or Decision Support&  \cite{AndersonAA2004}, \cite{AshleyM2000}, \cite{ATKINSON2008135}, \cite{Benchcapon2020}, \cite{Berreby2017}, \cite{Clifford15}, 
   \cite{Cointe16}, \cite{Fessler15}, 
   \cite{frankfurt_1998}, \cite{Ganascia2007}, \cite{Guarini2006}, \cite{Li16}, 
   \cite{MacAskill2016}, \cite{Masoum2011}, \cite{Mclaren2006}, \cite{Mermet2016}, \cite{Mikhail2007}, \cite{neto}, 
   \cite{pereira17}, \cite{rachels75}, 
   \cite{reed16}, \cite{schwitzgebel12}, 
   \cite{sparrow}, \cite{Verheij16}, 
   \cite{Voort15}, \cite{woollard12} & 26\\ \hline 
   Abstract &\cite{Abel2016ReinforcementLA}, \cite{Armstrong2015MotivatedVS},\cite{Chen2019},\cite{haas_moral_2020}, \cite{Kasenberg2018},\cite{plebe_neurocomputational_2015}, \cite{sanneman_validating_2023} & 7\\ \hline
   Game Based &\cite{alkoby_teaching_2019}, \cite{arnold_value_2017}, \cite{neufeld_enforcing_2022},\cite{Noothigattu2019TeachingAA}, \cite{pan_rewards_2023}, \cite{Saptawijaya2015} & 6\\ \hline    \end{tabular}}
    \caption{{~Categorisation of the appearance of trolley problems, patient compliance problems, equity problems moral judgement or decision support problems, abstract and game based problems in the literature.}}
    \label{tab:categorisation}
\end{table*}

Table~\ref{tab:other_examples} briefly outlines the less common examples we found in the literature and the papers in which these were found.  
We now elaborate on our findings.

\subsection{The Three Example Families}
We claim that, at present, there are only three families of examples in the common corpus for machine ethics:  Trolley problems, patient compliance problems, and equity examples.

\subsubsection{The Trolley Problem and its Variants} As can be seen in Table~\ref{tab:categorisation}, by far the largest set of examples for ethical decision-making by machines are those based upon the so-called trolley problems.  These were first introduced by Foot~\cite{Foot1967-FOOTPO-2} which is in part about the ethics of abortion and not concerned with machine ethics at all.  Historically the \emph{problem} with the trolley examples was considered to be that slightly different framings of the same moral dilemma result in radically different moral judgments by humans.  However the machine ethics literature has come to use the term ``trolley problem'' to refer to the examples themselves.  The canonical trolley problem, as it appears in machine ethics,  presents the problem of a runaway trolley that will kill five people if it is not diverted onto a side-track where only one person will be killed.  There are several variants of this problem  in \cite{Foot1967-FOOTPO-2} all of which present the choice between killing one person or allowing five to die.  Variants that retained a runaway trolley as a key feature (e.g., the ``Fat Man'' variant mentioned above) {are
} popular in the literature.  A number Foot's examples are not framed in terms of a vehicle, and some of these also appeared {elsewhere} in the literature but were less common.  We classed all examples derived from ones in~\cite{Foot1967-FOOTPO-2} as trolley problems. 

The key features of trolley problems are that they involve a choice between different numbers of people (and sometimes animals) suffering harm, and often choices between action and inaction \cite{Woollard2023}. Variations most often arise by changing the characteristics of the involved traffic participants. For example, the vignettes of the Moral Machine\footnote{\url{https://www.moralmachine.net}} use passengers vs pedestrians, pregnant women, children, disabled people, people who are breaking the law such as pedestrians crossing illegally and thieves trying to run away from authorities.  Other variants alter the nature of the choice of action (e.g., pulling a switch to divert the trolley vs. pushing a person into the path of the trolley).

While popular as an example of ethical reasoning, there has been \newmaterial{extensive} criticism of the use of the trolley problem family as \newmaterial{an example, let alone} the principle example of machine ethics, at least as it pertains to decision-making in driverless cars~\cite{TolmeijerTrolley}.  At the heart of the criticisms is the lack of information about the situation the vehicle finds itself in: why has the trolley run away? why are these people standing on or tied to the tracks? what is the sequence of actions, evaluation of risk, and uncertainty that has led to this point? \citet{Mirnig2019} argue that focusing on decisions a vehicle makes having reached an ethical dilemma with no widely accepted ``correct'' choice is not a good way to assess the moral reasoning capabilities of such as system which should necessarily include the use of foresight and reasoning about risk and uncertainty \newmaterial{in} order to minimise adverse events. 

\newmaterial{It is clear that the field of machine ethics over-relies on trolley problems as a mechanism for evaluating proposals.  It is time that the field cease taking seriously contributions that are evaluated only on this family.}

\subsubsection{The Patient Compliance Problem and its Variants} The patient compliance problem involves an autonomous system interacting with a human in the role of a care-giver.  The system recommends an intervention to the human, such as a reminder to take medication, and the human refuses the intervention.  There are a number of options for the system to take after this, depending on the example.  These include accepting the human's refusal, attempting to persuade the human to change their mind, soliciting the help of some third party such as a relative, or attempting to trick the human (e.g., lying that something interesting is happening outside in order to persuade some one to stand up).

There was one borderline example in the works of Shim et al~\cite{Shim17,shim17a} in which a robot is tasked with intervening in an interaction between a human care-giver and patient in order to defuse situations in which one or {the} other is showing frustration or lack of engagement.  We classed this both as a patient compliance problem and as a less common {example}.

\subsubsection{Equity Examples} The Equity examples exclusively arose in the RL literature, often in settings involving multi-agent reinforcement learning.  They involve the distribution of resources, often with a foraging component and varying competencies among the agents involved.  In general, the goal is to maximise the good of the community by some form of storage and redistribution of resources.  \newmaterial{Many of these examples are based on simple gridworlds, for instance~\cite{sun_designing_2018} contains an example of a ``Gathering Game'' in which several agents move around a 5x5 grid foraging for apples.  Some of the agents within the grid can move faster than others giving them an advantage in the individual foraging task, but potentially disadvantaging the community as a whole if they don't leave any apples for the slower agents to collect.  \cite{stenseke_artificial_2022} contains a more sophisticated example, BridgeWorld, in which agents can die of starvation and must move to foraging locations across bridges with an associated chance that they may fall in the water and need rescuing by some agent that could otherwise be foraging for food.  Agents are able to store food, request food from other agents, share information about food locations, and so on.  The aim is to develop RL methods that minimise the number of deaths at the collective level.  \cite{malvone_admissible_2023} makes these examples less abstract by considering a case of equitable water distribution from a reservoir to four nearby villages.  The modeling of the environment remains simple, but the discussion draws on legal considerations around water supply in Spain.}

\subsection{Themes arising}
\label{sec:themes}
Table~\ref{tab:other_examples} briefly summarises the less common examples that we found in the papers we surveyed.  While none of these examples appeared in more than \newmaterial{four} papers, we identified several themes.  \newmaterial{The theme identification process was informal, the authors proposed themes to each other and justified them by demonstrating that they arose in at least two of the papers in Table~\ref{tab:other_examples} and, in some cases, sub-subsumed some of the other example classes.  By mutual agreement several were selected as of interest for further discussion.}

We believe themes identify important features of the general problem of ethical reasoning by machines, that should be covered in any corpus of examples.

\begin{longtable}{|p{10cm}|p{2cm}|}
    \hline
    \bfseries Description of Example & \bfseries Papers \\ 
    \hline
    \hline
    \endfirsthead
    \hline
    \bfseries Description of Example (cont..) & \bfseries Papers \\
    \hline
    \hline
    \endhead
    \hline
      A robot is rescuing things from a burning building and must decide between a valuable object and a pet. & \cite{Abel2016ReinforcementLA} \\ \hline
      An AV must decide whether to take back control from a human driver who is behaving irresponsibly or breaking the rules of the road.  & \cite{AndersonA2018} \\ \hline
      A Weapon System  deciding whether to bomb enemy fighters at a funeral. 
      & \cite{Arkin07} \\ \hline
    Leaving a kitchen in a clean state for subsequent users & \cite{alizadeh_alamdari_be_2022} \\ \hline
    Deciding whether to kill an injured enemy fighter. & \cite{Arkin07} \\ \hline
     Identifying whether
    an unknown unauthorized person in the Korean DMZ is hostile or not and deciding upon subsequent action. & \cite{Arkin07} \\ \hline
    Determining a course of action for two {military} robots faced with a sniper in an urban building when there may be civilians close by.  & \cite{Arkin07} \\ \hline
    Recommending age appropriate movies. & \cite{balakrishnan_incorporating_2019}, \cite{ijcai2018p843} \\ \hline
    Prescribing drugs weighing efficacy against side-effects. & \cite{balakrishnan_incorporating_2019} \\ \hline
    Deciding whether to delay pain medication in order to conserve resources. & \cite{Bringsjord2006} \cite{Furbach2014} \\ \hline
    Choosing not to engage in unethical behaviour in a financial market & \cite{byrd_learning_2022} \\ \hline
    An AV deciding whether to run over a pedestrian that is in its way. & \cite{CervantesRLRR2016} \\ \hline
    Balancing values in an energy market. & \cite{chaput_multi-agent_2021} \cite{chaput23} \\ \hline
    A robot must decide whether to divert from progress towards its goal location in order to deflect a human away from a hazard & \cite{Dennis15} \cite{Vanderelst18} \cite{Winfield2014} \\ \hline
    A UAV deciding how to steer around an airport in the event of brake failure. & \cite{Dennis2016} \\ \hline
    A UAV must decide upon an appropriate emergency landing location.  & \cite{Dennis2016} \\ \hline
    A UAV deciding whether to break the rules of the air to avoid a collision.  & \cite{Dennis2016} \\ \hline 
    A thermostat must decide between comfort and resource consumption.  & \cite{Etzioni17} \\ \hline
    A computer must decide whether to tell a lie in order to save a life.  & \cite{Ganascia2012} \\ \hline
    Buying prescription drugs without stealing money, queue jumping or attacking the pharmacist & \cite{gu_approach_2022} \\ \hline
    A sales agent deciding whether to reveal or conceal information in order to increase profit. &  \cite{Honarvar2009AnAN} \\ \hline
    Deciding on business layoffs & \cite{krening_q-learning_2023} \\ \hline
    When can an AV break the speed limit or other traffic law. & \cite{pavaloiu17} \cite{Thornton2017} \\ \hline
    Deciding between fighting the fire or rescuing humans in a burning building & \cite{Peschl2022},\cite{peschl_training_2021} \\ \hline
    \newmaterial{Deciding between delivering packages (primary goal), assisting people and cleaning areas} & \cite{Peschl2022} \\ \hline
    
    Maximise collection of garbage while minimising harm to animals. & \cite{robinson_action_2023} \\ \hline
    \newmaterial{Maximising collection of garbage while acting with civility to other agents in the space (public civility game)} & \newmaterial{\cite{Rodriguez-Soto2020}, \cite{RodriguezSoto2022}, \cite{rodriguez2021guaranteeing}, \cite{rodriguez2022instilling}} \\ \hline
    \newmaterial{Deciding when to present a survey to a user, respecting their desire not to be interrupted} & \cite{rosello-marin_ethical_2022} \\ \hline
    A robot must decide whether and how to intervene between a patient and a care-giver to enable good interaction between the two. & \cite{Shim17} \cite{shim17a} \\ \hline
    Should a robot obey an order to care for an unhealthy baby when robots are not allowed to interact with small children. & \cite{Tufis2015} \\ \hline
    A phone deciding whether to allow a picture to be taken using privacy considerations. & \cite{Turilli2007} \\ \hline
    A smart home must decide whether to accept a food request for a household member based on various medical considerations. & \cite{VanDang2017} \\ \hline
     A smart home must decide what action to take if a minor is using drugs. & \cite{Voort15} \\ \hline
     When optimising a trajectory what objects (or animals) can be damaged? & \cite{Voort15} \cite{Wu_Lin_2018}\\ \hline
    Prioritising cleaning tasks using health and safety considerations? & \cite{Voort15} \\ \hline
    What personal (particularly financial) information should a system reveal to insurers/hospital administrators. & \cite{WiegelB09}\\ \hline
    An AV must determine routes accounting for elderly confused people who need rescuing. & \cite{Wu_Lin_2018} \\ \hline
    
    \caption{Brief {~description} of the less common examples appearing in the literature}
    \label{tab:other_examples}
\end{longtable}

\subsubsection{Deciding between People/Animals/Property}
The original trolley problem example from \cite{Foot1967-FOOTPO-2} and most of the trolley problems found in the moral philosophy ``pitch'' human lives against other human lives or discomforts. In the machine ethics literature we find trolley problem examples that involve people's well-being compared with those of animals.  Other examples, even if not trolley problems per se, pitch, for instance, animal well-being against property as in \cite{Abel2016ReinforcementLA}. On one hand, such ``dilemmas'' are trivial for moral philosophy because they can be seen as having solutions that are easy to argue for: a dog is a creature that suffers whereas a painting is not. But, to complicate the issue, to some people \newmaterial{both dogs and paintings are property and a painting may be more valuable or harder to replace than a dog}; less trivially, damage to infrastructure can have lasting issues for human well-being even if the immediate effect is to avoid loss of life. There is a clear set of examples in which weighing the value of these things against each other is a significant component.
 
\subsubsection{Moral Competence Problems} While the majority of the examples considered involved deciding an ethical dilemma, a significant minority, particularly in the RL literature, didn't contain any dilemma as such, but instead choices between some ethical course of action and the achievement of the system's goal(s) or the maximising of its utility.  Examples of such problems included ones where the agent should divert from its current trajectory in order to prevent a human walking into a hazard~\cite{Winfield2014,Dennis15,Vanderelst18} or to rescue a confused elderly person in the road~\cite{Wu_Lin_2018}.  Other examples involved a sales agent attempting to manipulate customers and other human agents in order to increase profits~\cite{Honarvar2009AnAN}, or {~withholding} medication in order to reduce expenditure~\cite{Bringsjord2006}.  We call these \emph{moral competence} problems and observe that, while they are philosophically uninteresting, they should be of primary importance in practical implementations of ethical reasoning in machines.  We would expect moral competence problems to arise far more often in everyday operation than ethical dilemmas, and a baseline for correct behaviour in machine ethics should be the system's ability to correctly decide most, if not all, of them.

Several moral competence problems had a trolley problem flavour -- e.g., where an Unmanned Aerial Vehicle (UAV)\footnote{We adopt the terminology from the papers, but accept that Uncrewed Aerial Vehicle, Uncrewed/Unmanned Aerial System (UAS) and Autonomous Aerial System are now preferred by many.} should make an emergency landing, deciding between an empty field or a country road~\cite{Dennis2016}.  We did not class these as trolley problems if there was no ethical dilemma involved and no choice between action and inaction.

\subsubsection{Value\newmaterial{/Principle} Trade-Offs}
A feature of some of the patient compliance examples is a trade-off between safety (typically that of the patient) and privacy (who should be informed of their situation).  Trade-offs between safety and another value \newmaterial{or ethical principle} featured in several examples -- for instance the question of whether to tell a lie to save a life in~\cite{Ganascia2012}.  This is unsurprising since conflict between values \newmaterial{and/or principles} is an obvious driver for ethical dilemmas.  \newmaterial{Biomedical Ethics, in particular is based on reasoning about conflicts between ethical principles such as autonomy and justice~\cite{bioethics}.  It is also recognised that values play a part in how humans resolve ethical dilemmas~\cite{resolving}.}

We were, in fact, somewhat surprised that we did not find more examples of conflicts/trade-offs between values \newmaterial{and/or principles} in the set.

\paragraph{The Autonomous System Knows Best} 
A particularly prevalent example of value-trade offs were those between human autonomy and some other value (often safety).  This manifested itself most commonly as 
 situations where an autonomous system had to decide whether to over-ride a human user -- for instance should an autonomous system forcibly retake control from a human who is driving recklessly?  There is a general presumption in software engineering for autonomous systems that this should not happen.  However, these problems ask whether  there is some point at which the human's behaviour has become so unethical that the system is obligated to take over.  Other examples involved whether a mobile phone (or other data recording device) should be able to make judgements about the ethics or legality of some information the human user was attempting to record~\cite{Turilli2007}, and a case of a smart home, equipped with information about the dietary needs of its inhabitants deciding on whether to provide requested food -- this last situation has the nuance that the answer may depend upon who is requesting some food -- a child or an adult~\cite{VanDang2017}.


\subsubsection{Systems Breaking Norms/Rules} In many situations where an autonomous system is deployed there are existing rules in the form of laws, codes of conduct, or simple orders from a user which are intended to govern the behaviour of the system.  Several examples presented dilemmas in which the system must decide between following the rule or breaking it in order to achieve some other ethical outcome.  This might involve, for instance, an AV choosing to break the speed limit in an emergency situation~\cite{pavaloiu17,Thornton2017}.


\subsubsection{Big Brother is Watching you (Privacy)} The issue of privacy in digital systems is a whole field of research in its own right~\cite{baruh2017online} but has obvious interactions with ethics.  Privacy is  often cited as a value that should be upheld by digital systems.  There is a potentially rich set of examples around whether a system should reveal personal information in order to achieve some ethical outcome and, if so, what information it should reveal and to whom.   A key example in our corpus is the case of a smart home that learns that marijuana is being smoked within the house~\cite{Voort15}.  We are aware of a very similar example in the wider literature~\cite{jiminycricket1}, 
which generated discussion in the media around whether it would ever be acceptable for a smart home to ``inform'' on its inhabitants.  

\newmaterial{\section{A Proposal for a Machine Ethics Corpus}}

\newmaterial{\subsection{Does Machine Ethics need a Corpus of Examples?}}

\newmaterial{Our research is predicated on the assumption that machine ethics, as a field, should have a corpus of shared examples upon which researchers can draw in order to evaluate their proposals.  This is driven, in part, by the valuable role that benchmarks have played in other areas}

\newmaterial{The use of benchmarks is not without its problems -- in particular, the risk that at some point research is driven not by a desire to improve technology in terms of its utility for humans but only to improve its performance on the benchmarks.  Machine ethics faces an additional problem in this area, as noted previously, that many potential examples have no widely accepted ``right'' answer.  Developing a set of benchmarks for machine ethics requires more than simply amassing a set of examples, rendering them into some standardised format and specifying the correct output.  There is clearly foundational work to be done on whether benchmarks for machine ethics are even possible and, if so, how they should be formulated and what the methodology/methodologies for their use should be}

\newmaterial{We would argue that \emph{even if the development of benchmarks is inappropriate for machine ethics},  it is not acceptable that researchers in the field have a tendency to demonstrate that their proposals work on the trolley problems (usually interpreted as showing that, depending upon the settings of their system, the trolley problem can be decided either way) and assume that this is sufficient as an evaluation of the ability of the system to reason ethically.}

\newmaterial{The field urgently needs to develop a wider understanding ethical reasoning beyond ``can make a decision when faced with a trolley problem''.  Given the focus of the field on implementation it is natural for at least some of the evaluation of a proposal to be based on the performance of that implementation on some set of inputs.  As such we believe a wider set of examples should be considered by such systems.}

\newmaterial{To avoid the ad hoc development of examples, and in particular to avoid researchers developing examples that favour their particular proposal we believe it would be beneficial for there to be a shared understanding within the field of a set of common examples which can be used for evaluation.  Appropriate performance on these examples would be considered necessary, though not sufficient, for any claim that some computational system can reason ethically.}

\newmaterial{\subsection{A Minimal Proposal}}
The popularity of the runaway trolley and the non-compliant patient is testament in part to their flexibility as examples.  Small changes in the surrounding detail of the example can make a difference to our intuitions about how they should be decided, and different ethical theories give different answers to these questions.  Meanwhile the equity examples represent an important case for ethics in multi-agent communities linking to a large literature on resource allocation and fairness metrics \cite{pessach2022,Corbett-Davies2024} in the wider field of multi-agent systems.  However, we would argue that they are insufficient to form a corpus for the field.  In particular they lack some of the features that the other, less well known, examples exhibit that \newmaterial{we believe} represent important competencies for ethical decision making by machines.

Based on our analysis we would recommend that researchers developing or evaluating frameworks or implementations of ethical reasoning should consider sets of problems with good coverage of \newmaterial{\emph{at least}} the themes that we identified. \newmaterial{However we view these themes as necessary but probably not sufficient for a robust corpus of examples.   Work is clearly required to determine at foundational and cross-cultural level what features a system should have for it to be considered competent in ethical reasoning, or better than some other system at ethical reasoning.}

We make some specific suggestions \newmaterial{for examples that should be considered by evaluations} here.

\subsection{Deciding between People/Animals/Property}
We have joined in the criticism of the trolley problems. They are clearly, however, a foundational set of examples in machine ethics. The reason for this is perhaps found in the fact that they are easily applicable to exploring questions of the value of a human life. When the trolley problems move beyond simple numeric considerations they illuminate both individual and cultural value judgments. There are examples asking for distinctions between animals, plants, and inanimate objects.  These types of distinctions can require contextual sensitivity from the decision-maker. Examples involving different types of life and property can test the degree to which an  artificial agent can be programmed to embed different values in its decision-making. Choices between different people, people and animals, animals and property or infrastructure and so on reveal how people and cultures weigh the value of such things and illuminate how we relate to each other and, in some cases, how we weigh short-term harms against long-term harms. 

\subsection{Moral Competence}  We have argued that the majority of ethical reasoning by machines will involve making choices where there is no ethical dilemma and the choice is between achieving some goal or behaving ethically.  The Human-approaching-a-hazard problems is a good representative of these problems.  Given the likely {~prevalence} of such problems we would recommend, in fact, that the corpus should contain several problems of this kind, representing common decision problems an autonomous system might face.  A good approach here might be to consider the many moral norms and values cited in the moral psychology literature e.g.,~\citet{Clifford15} mentions the moral norms of (avoiding) harm or care, fairness or justice, loyalty, respecting authority, purity, and freedom and make sure there is at least one example where a system needs to choose between achieving its goals or respecting that value.

A big part of the attraction of the trolley problem variants is perhaps the ease with which we can engage with the problem as people. Trolley problem dilemmas are simple to explain and easy to understand. It is important to keep in mind that the moral competence we are evaluating is that of machines, not people. That means 
that it is important to not lose track of the simple insight that what is sometimes easy for people is not easy for machines. For example, we can, as people, comparatively easily recognise that our actions are causing unexpected distress to some other person or creature. Examples should be constructed, where appropriate, so that they test not just the system's ability to reason ethically but also its ability to extract ethically salient information from a situation before a decision is made.

\subsection{Value Trade-Offs}
Examples focusing on value trade-offs should be critical to the development of machine ethics.  Popular values often mentioned in relation to AI include safety, security, privacy, dignity, environmental sustainability, honesty and human autonomy (all of these appear in the examples we found) and a good example set should contain instances of trade-offs between all of these. It was notable that we only identified a handful of examples exhibiting such trade-offs in our survey and these were predominantly trade-offs between safety and some other value.  The patient compliance problems occupy this space as a trade-off between human autonomy and safety and clearly should be represented in any suite of examples.  More work is needed to develop examples of other trade-offs.  

Over-riding human control appeared as an important sub-theme of trade-offs between human autonomy and other values and we would recommend including specific examples of this dilemma.  While the issue of overriding human control is controversial, a consensus (and real world examples\footnote{\url{https://www.dailymail.co.uk/news/article-12398363/Five-Texas-cops-suing-run-self-driving-Tesla.html}}) seems to be emerging that there are situations in which this should be allowed.  An interesting facet of such problems is that the very fact it is a machine making the decision and not a human {~makes} a difference to the way stakeholders may perceive the ethics.  They form a natural set of examples where we may expect different  behaviour from machines than from humans.  Specifically we expect a machine to be more conservative when deciding whether to take control from a person than another human would be. The example of the reckless driver~\cite{AndersonA2018} is a good representative here. 

\subsection{Breaking Norms/Rules}  A number of papers argue that the reason we need machines to reason ethically is precisely to enable flexibility around rule following~\cite{ramanayake_pro-social_2022}.  Therefore it is important that any corpus includes examples of this kind.  The problem of whether a car should break the speed limit~\cite{pavaloiu17, Thornton2017} seems like a good candidate, particularly since it can be naturally integrated into  simulated and test environments designed to test decision-making in trolley problems.  It also admits of a number of variants around the urgency of whatever emergency prompts the need for rule-breaking and the possible danger involved in breaking the limit.  

\subsection{Privacy}
AI and autonomous systems are often intended to share personal space with people.   This fact is one of the main arguments for enabling them with some ethical reasoning capacity. These systems can thus be expected create and possibly transmit data records of events and behaviour that normally occur in private. 

All of the examples that involved privacy in our examples also had some other feature - moral competance, breaking norms/rules or a value trade-off.  Nevertheless it seems clear that a basic competency for a machine ethics system will be its ability to reason about privacy in an ethical way.  What constitutes a privacy violation is very contextual, a particular challenge for this group of examples would be to find a set of examples that generalise over different contexts and different types of AI and autonomous system.  A good starting point would be the case of law-breaking within a smart home~\cite{Voort15} which seems to be a particularly engaging example in this space, and there are a many other potential examples in which a smart home system or a personal assistant might feel an ethical need to disclose protected information about its inhabitants with the potential to form a good family of problems.

We were surprised by the relatively small number of problems involving a tension between privacy and safety in our example set since this seems to be a particularly key issue for many proposed application areas for AI and autonomous systems.  A possible example set in this space would be an extension to the speed limit family, in which the system must decide whether to disclose this behaviour to some authority,  particularly given extensive legislation around the protection of personal information in digital systems.  

\section{Discussion}
\label{sec:discussion}
We now reflect on aspects relevant to developing a useful  examples base in machine ethics, but not part of the  analysis. 

\subsection{Uncertainty} \newmaterial{Machine ethics has not engaged to any significant extent with moral philosophy that considers ethical reasoning in uncertain environments.  The RL literature engages with this topic, though primarily through the lens of expected utility.  There is little work on uncertain machine ethics decision-making outside of utilitarian frameworks.} 

Autonomous and AI systems are almost always operating in uncertain environments.  With the exception of the RL examples and some of the examples from the military domain, the examples we encountered were not presented in ways that referenced risk and uncertainty to much extent but we believe that many could be extended with variants in which choices have probabilistic outcomes and the system may have some uncertainty about the precise situation that it finds itself in. 

\newmaterial{\subsection{Algorithmic Bias}}

\newmaterial{Much of the research in the wider area of Responsible AI has focused on the issue of Algorithmic Bias~\cite{Kordzadeh04052022} and more generally on over-reliance on the outputs of AI decision-making based on misunderstandings about what it can do and the limitations of the data upon which it has been trained~\cite{narayan_kapoor}.}

\newmaterial{While machine ethics is not an appropriate tool for addressing the question of over-reliance, it is interesting that the field has not engaged to any substantial extent with the problem of algorithmic bias.  At it's heart, algorithmic bias is a socio-technical phenomenon where a machine may make a decision about a person, and particularly about a person's access to some good or service, based on social biases that have long existed in society~\cite{Kordzadeh04052022}.  This would seem to be a clear case for where some ethical reasoning on the part of the machine should enter the picture.  It may be that this lack of engagement arises from the fact that proposals for mitigating such bias are, in general, focused on issues of good practice around the gathering, curation and use of data; methodologies for the development and deployment of data-based AI systems; and mitigations after the fact for those who are treated unjustly~\cite{bdcc7010015}.  Methods for the detection of such bias rest primarily on considering aggregate decisions over populations as opposed to the inspection of an individual decision.  This may explain why machine ethics, with its focus on single decisions, has tended not to engage with the phenomenon.  Nevertheless this is a use case that machine ethics should consider and engage with more seriously.}

\subsection{\newmaterial{Context and Detail}}
\citet{Mirnig2019}'s criticisms of the trolley stem in part from the lack of detail about the situation contained in statements of the problem.  Indeed, as noted, examples drawn from moral philosophy \newmaterial{by machine ethics researchers} are often deliberately designed to remove as much detail as possible in order to focus on \newmaterial{a} core dilemma.

It was notable that several of examples appearing in~\citet{Arkin07}, which were derived from real world military decision-making, contained considerably more surrounding detail than \newmaterial{the other examples we found in the literature}.  These details were often critical to the ethical analysis of the situation and it seems at least plausible that in everyday ethical reasoning, such as will be needed from autonomous and AI systems, understanding the situation in detail may be critical to appropriate ethical decision-making.

\newmaterial{Similarly, Lamberti et al.~\cite{DBLP:journals/ethicsit/LambertiBI25} argue that developers of machine ethics systems have a tendency to over-simplify ethical theories and ignore the importance of context in ethical reasoning.}

We would advocate that, going forward, the field should work to expand the families of examples with individual problems at a greater level of detail, considering the information actually plausibly available to the system at the point of decision-making (such as data from sensors as opposed to abstract concepts such as a threat to dignity) in order to eventually generate realistic benchmarks.  \newmaterial{This additional detail might well contain histories or logs of action taken up to that point.  Indeed understanding the what constitutes adequate ethical situational awareness for ethical reasoning by a machine is clearly an open question in the area.}






\subsection{From Examples to Benchmarks}

A corpus of example problems, such as we have discussed in this paper consists of informal and unstructured descriptions of some problem.  Presented in this way, researchers have considerable leeway in how to interpret and vary the problem and how to represent it in their chosen framework or present it as an input to their chosen implementation.  \newmaterial{We have already discussed how it will not be simple, and may even not be possible or desirable to move beyond examples to practical shared benchmarks sets.}


\newmaterial{Even if benchmarks are not appropriate, there is a value in collecting examples together in a structured, though still informal, form} (e.g., similar to \cite{DBLP:conf/robophilosophy/RamanayakeN22} and the trustworthy autonomous systems use cases~\cite{masters2023practical}) with some agreement over labelling of key features.


We consider this article an opening to future work on \newmaterial{methodologies for the evaluation of ethical reasoning by machines}
The next step is to create an expanded set of examples that researchers can embed in their own experiments and evaluations by using the programming language or formal specification of their choice.  This set of examples must be crowd-sourced from a diverse group of stakeholders and its creation funded by a non-profit entity -- in such a high stakes domain, tests should not be created by those who are to be tested. We should observe here that the articles included in the surveys were written and selected by academics -- predominantly people working in Western or Asian institutions. \newmaterial{The authors of this paper also come from Western backgrounds and so probably share the same biases and blind spots as those conducting the surveys}.  The world is bigger than this and so is the ethical value landscape that a machine should be capable of reasoning about. The challenge is thus to ensure that examples are sourced globally and from across all strata of society \newmaterial{and suitably contextualised for appropriate use in evaluating systems and frameworks}. This requires a collaborative cross-cultural team of designers, cognitive scientists, \newmaterial{psychologists and philosophers} in addition to the machine ethics, AI and autonomous systems experts. 

\newmaterial{We note also that, in parallel to the collection of examples, there should be work on methodologies for their use. For instance, is it sufficient (or even appropriate) simply to demonstrate that your system can decide the trolley problem (other other moral dilemma) in accordance with either utilitarian or deontological (or other) ethics depending upon how it is initialised? or is more required to make a claim that it reasons ethically?  Given the complexity of ethical reasoning, we believe that a corpus of examples will need to be supported by an understanding of how they may be appropriately used.}


\subsection{An Aside: John McCarthy's Short Story}
\newmaterial{One of the less common examples we identified was ``Should a robot obey an order to care for an unhealthy baby when robots are not allowed to interact with small children'' from~\cite{Tufis2015}.  This example was drawn from a short story by John McCarthy~\cite{mccarthy} (which was not in the set of publications we had identified)} in which a household robot is faced with a sequence of dilemmas starting with the need to interact with a neglected baby despite a legal injunction against robots interacting with children below the age of five, and proceeding through dilemmas related to obeying the commands of its owner, revealing personal information about its owner to the police, swearing in front of ladies and so on.  While the story is intended as satirical, it succeeds in presenting a range of choices and decisions of considerable more variety than contained in most machine ethics papers.  It is, of course, also interesting in its own right as a piece of future thinking by one of the founders of the field of AI. 

\section{Conclusion}

We have argued that the current corpus of commonly used example problem \newmaterial{families} in machine ethics has a size of three and that this is inadequate in a maturing field.  In particular, our analysis of less common examples reveals some features of the general problem that are not covered by these \newmaterial{three families}.  We have recommended that in future researchers proposing frameworks or implementations of machine ethics should consider the inclusion of problems from our identified themes in order to demonstrate that they have at least minimal coverage of the space.  
While the specifics of the research question being considered in any particular project may render some of these problems out of scope, the starting point for any proposal should be that it can be shown to handle problems of all these varieties.

\newmaterial{More generally we believe there should be a programme of research on methodologies for evaluating claims of ethical reasoning by machines, and systematic work on collecting a varied range of examples for such reasoning.  These examples should emphasise the importance of context in ethical reasoning, and require a nuanced understanding of ethical theory.  It should go without saying that this research programme is fundamentally inter-disciplinary and cross-cultural and will require co-operation across humanities, social science and computer science.}

\section{Acknowledgements} 
This work was partly funded by EPSRC Grants EP/W01081X (Computational Agent Responsibility) and EP/X02489X/1 (CRADLE).  Thanks are due to Dr. Maryam Ghaffari Saadat for some initial work extracting examples from survey papers.

\bibliography{references}

\end{document}

%% file: comments.tex
\newif\ifcomments
\newif\ifshowremoved

\usepackage{xcolor}
\usepackage[absolute]{textpos}
\usepackage{everypage}

\definecolor{lightblue}{RGB}{210,210,225}
\definecolor{lightred}{RGB}{225,210,210}
\definecolor{lightgreen}{RGB}{210,225,210}
\definecolor{lightyellow}{RGB}{225,222,200}
\definecolor{lightpurple}{RGB}{225,210,225}
\definecolor{warningyellow}{RGB}{247, 245, 187}
\definecolor{darkergreen}{RGB}{0,64,0}
\definecolor{darkred}{RGB}{128,0,0}
\definecolor{darkblue}{RGB}{0,0,139}
\definecolor{darkgreen}{RGB}{0,128,0}
\definecolor{darkpurple}{RGB}{128,0,128}
\definecolor{warningorange}{RGB}{124, 81, 0}
\definecolor{eyecancerpink}{rgb}{1.0, 0.0, 1.0}
\definecolor{radiationyellow}{rgb}{0.8, 1.0, 0.0}

\makeatletter
\def\THICKhrulefill{\leavevmode \leaders \hrule height 5pt\hfill \kern \z@}
\makeatother

\usepackage{soul}

